\documentclass{optica-article}

\journal{opticajournal}
\articletype{Research Article}

\usepackage{amsmath}
\usepackage{booktabs}
\usepackage[section]{placeins}

\begin{document}

\title{Navigating two-dimensional bandgap landscapes for the deterministic design of all-van der Waals nanobeam photonic crystal cavities}

\author{Yifan Zheng,\authormark{1} Bhabani Sankar Sahoo,\authormark{1} Songyu Yao,\authormark{1} Shachi Machchhar,\authormark{1} Chirag Chandrakant Palekar,\authormark{1} Sven Rodt,\authormark{1} Stephan Reitzenstein,\authormark{1,*} and Aris Koulas-Simos\authormark{1,*}}

\address{\authormark{1}Institut f\"ur Physik und Astronomie, Technische Universit\"at Berlin, 10623 Berlin, Germany}

\email{\authormark{*}Corresponding authors: aris.koulas-simos@tu-berlin.de, stephan.reitzenstein@tu-berlin.de}
 
\begin{abstract*}
Photonic crystal nanobeam cavities offer strong light-matter interaction through high quality factors and small mode volumes, but conventional single-parameter tapering limits the control over their competing confinement characteristics. Here, we present a deterministic design approach that exploits a two-dimensional photonic bandgap landscape to jointly tailor the lattice constant and transverse hole dimensions of nanobeam cavities. By prescribing a spatial mirror-strength profile and selecting geometrical trajectories based on mode continuity, the method enables systematic control of the trade-off between quality factor and mode volume without global optimization. Applied to a WS$_2$/hBN heterostructure incorporating a MoSe$_2$ monolayer, the approach yields a nanocavity with a quality factor of $Q= 2.25 \times 10^4$, an effective mode volume of 0.523 $(\lambda/n_\mathrm{eff})^3$, and a Purcell factor of 860. Compared with a lattice-constant-only taper, the proposed design reduces the mode volume by 38\% while maintaining a comparable quality factor, resulting in a 75\% enhancement of the Purcell factor. Numerical fabrication-tolerance analysis further demonstrates the response to systematic ($\pm$3 nm) and random ($\pm$5 nm) geometric deviations. These results establish a systematic framework for exploring multi-parameter nanobeam cavity designs and improving their light-matter interaction performance.
\end{abstract*}

\section{Introduction}
\label{sec:1}
Atomically thin transition-metal dichalcogenides (TMDCs) and van der Waals (vdW) heterostructures offer a versatile materials platform for integrated nanophotonics and for the control of light-matter interaction \cite{Geim2013,MakShan2016,Novoselov2016,Wang2018,Palekar2024,Sahoo2026}. In the monolayer limit, semiconducting TMDCs exhibit direct optical bandgaps and strongly bound excitons, giving rise to pronounced optical transitions \cite{Mak2010,Splendiani2010,Wang2018}. These properties make them promising active media for nanoscale light sources \cite{Withers2015}, lasers \cite{Wu2015,Koulas-Simos2024}, and quantum-photonic devices \cite{He2015,Koperski2015,Paralikis2025}. Their layered structure also enables heterostructures with controlled thickness and composition, including architectures in which an optically active monolayer is embedded within higher-index vdW layers that guide and confine light \cite{Munkhbat2022}. Recent studies of integrated quantum light sources on vdW platforms \cite{Metuh2025} and all-vdW nanobeam lasers \cite{KoulasSimos2026} illustrate the high potential of this approach. The central challenge is therefore not an intrinsically weak optical response of the monolayer, but the efficient coupling of its excitonic transitions to a suitably engineered optical mode.

Optical microcavities offer a means of controlling spontaneous emission by modifying the local photonic density of states through the Purcell effect \cite{Vahala2003}. For a suitably positioned and oriented emitter, resonant enhancement depends on the cavity quality factor $Q$, effective mode volume $V$, and emitter-field overlap \cite{WuGurioliLalanne2021,Binkowski2025}. The latter can be maximized by monolithically integrating the active monolayer into a TMDC-based nanoresonator, which is particularly attractive because the monolayer overlaps with the high-intensity core of the field profile rather than coupling only to the evanescent tail of the guided mode. On the other hand, a high $Q$ does not by itself ensure a large experimentally accessible emission enhancement. In fact, a narrow cavity linewidth can limit spectral overlap with a broadened excitonic transition and make coupling sensitive to detuning \cite{Binkowski2025}. Advanced cavity designs must therefore balance radiation losses, mode confinement, spectral compatibility, and spatial overlap with the active layer.

One-dimensional photonic crystal (PhC) nanobeam cavities are attractive in this context because they combine wavelength-scale confinement, potentially high quality factors, and a compact waveguiding geometry \cite{Akahane2003,Deotare2009,QuanLoncar2011}. Their localized resonances are commonly formed by gradually varying the geometry of a periodic waveguide between the cavity center and its surrounding mirrors. Such tapering modifies the local photonic band structure and mirror strength, thereby controlling the cavity-mode envelope and radiative losses \cite{Song2005}. Deterministic approaches connect the taper geometry to the mirror strength of the underlying periodic structure, providing a physically motivated route to high-$Q$ nanobeam cavities without a global optimization of the complete three-dimensional device \cite{QuanLoncar2011}. In many implementations, however, the taper follows a one-dimensional trajectory through the geometric parameter space: only the lattice constant or a hole dimension is varied, while other dimensions remain uniform along the cavity and act only as global design parameters \cite{Deotare2009}. This restriction limits the available trajectories through the bandgap landscape and can constrain the trade-off between $Q$ and $V$ \cite{Lalanne2003}. Introducing a second tapered parameter expands the accessible design space, but raises the question of how to select a smooth trajectory that preserves local mode continuity without resorting to an unconstrained multidimensional optimization. Fabrication-induced variations of the hole geometry introduce an additional practical constraint \cite{Patterson2009,Kuramochi2005,Plock2024}.

These considerations motivate a methodology in which the desired evolution of mirror strength is specified first and the corresponding geometry is subsequently obtained from the multidimensional band structure. A two-dimensional mirror-strength map identifies families of geometries with equivalent local attenuation, allowing a prescribed confinement profile to be realized while using the remaining geometric freedom to maintain mode continuity and smooth structural transitions. This strategy is relevant to TMDC-based nanobeams, where the cavity geometry must also accommodate the optical properties and layer structure of a vdW waveguide. In closely related MoSe$_2$/WS$_2$ nanobeam resonators, Binkowski \textit{et al.} employed Bayesian optimization to enhance the calculated Purcell response \cite{Binkowski2025}. Their work demonstrates the promise of the material architecture and motivates a complementary design question: can a high-performance taper be constructed directly from the local photonic band structure using physically interpretable selection rules? The contribution pursued here is thus not deterministic nanobeam design itself, which is already established \cite{QuanLoncar2011}, but its extension to a two-parameter geometric trajectory constrained by mirror strength and mode continuity.

Here, we develop a deterministic two-parameter design approach for PhC nanobeam cavities by navigating a two-dimensional mirror-strength landscape evaluated as a function of the lattice constant and the hole radius. We apply this approach, which is applicable to any PhC nanobeam architecture, to a $\text{MoSe}_2$ monolayer encapsulated by hexagonal boron nitride (hBN) and embedded between $\text{WS}_2$ waveguide layers on a $\text{SiO}_2$ substrate. The encapsulation in hBN serves both the reduction of inhomogeneous excitonic broadening and the hindering of carrier transfer from the active layer to the surrounding WS$_2$-bulk layers \cite{hBNenc,Cadiz2017,Ajayi2017}. The nanobeam contains elliptical holes whose lattice constant $a$ and transverse semiaxis $r_y$ are varied simultaneously, while the longitudinal semiaxis $r_x$ remains fixed. From the periodic-waveguide band structure, we construct a mirror-strength map, prescribe its evolution along the taper, and select a continuous geometric trajectory using local mode-overlap and smoothness criteria. The resulting design exhibits a simulated quality factor of $Q=2.25\times10^4$, an effective mode volume of $0.523(\lambda/n_{\mathrm{eff}})^3$, and a calculated on-resonance Purcell factor of approximately 860 for an in-plane dipole in the MoSe$_2$ layer, referenced to bulk MoSe$_2$. We compare its optical performance with single-parameter tapers and examine its sensitivity to systematic and random geometric perturbations. The study thereby combines a transferable, physically guided multi-parameter cavity-design method with its application to integrated TMDC heterostructures.

\section{Design principles and methods}
\label{sec:2}
\subsection{Figures of merit}
\label{sec:2-1}

To assess their potential for maximizing light-matter coupling, the nanobeam cavity designs are compared using four figures of merit: the quality factor $Q$, the normalized mode volume $V_{\mathrm{norm}}$, the Purcell factor $F$, and the optical confinement factor $\Gamma_{\mathrm{active}}$ of the MoSe$_2$ monolayer \cite{Vahala2003}. The resonance wavelength and quality factor are obtained from the complex eigenfrequency
$\tilde{\omega}=\omega_{\mathrm{r}}+i\omega_{\mathrm{i}}$ of the cavity mode, where $\omega_{\mathrm{i}}<0$:
\begin{equation}
\label{eq1}
Q=\frac{\omega_{\mathrm{r}}}{-2\omega_{\mathrm{i}}},
\qquad
\lambda=\frac{2\pi c}{\omega_{\mathrm{r}}}.
\end{equation}
The calculated quality factor accounts for radiative leakage from the cavity and material absorption included in the electromagnetic model, while scattering-induced losses are neglected \cite{Christopoulos2019,Koulas-Simos2022}. In the present simulations, material absorption is included only for the $\text{SiO}_2$ substrate via its complex permittivity \cite{Rodriguez-deMarcos2016}, while the WS$_2$ and hBN layers are treated as lossless and the active MoSe$_2$ monolayer is assumed to operate at optical transparency. This allows us to evaluate the cavity performance in the absence of net absorption or gain in the active medium. The effective mode volume is calculated from the simulated electric-field energy distribution as
\begin{equation}
\label{eq:modevolume}
V_{\mathrm{cav}} = \frac{\int_{V} \mathbf{E}^*(\mathbf{r}) \cdot \mathrm{Re}[\boldsymbol{\varepsilon}(\mathbf{r})]\,\mathbf{E}(\mathbf{r})\,d^3r}{\left[\mathbf{E}^*(\mathbf{r}) \cdot \mathrm{Re}[\boldsymbol{\varepsilon}(\mathbf{r})]\,\mathbf{E}(\mathbf{r})\right]_{\mathbf{r}_{\max}}},
\end{equation}
where $\mathbf{r}_{\max}$ denotes the position of maximum electric-field energy density \cite{Kristensen2012,Seidler2013}. For comparison across the different cavity designs, the mode volume is normalized as $V_{\mathrm{norm}}=V_{\mathrm{cav}}/ (\lambda/n_{\mathrm{eff}})^3$, with $n_{\mathrm{eff}} = \sqrt{\varepsilon_{xx}} = \sqrt{17.360} \approx 4.17$ corresponding to the in-plane refractive index of $\mathrm{WS_2}$ at the design wavelength. The Purcell factor quantifies the cavity-induced enhancement of spontaneous emission and is defined as
\begin{equation}
\label{eq2}
F(\omega)=
\frac{\Gamma_{\mathrm{cav}}(\omega)}
{\Gamma_{\mathrm{bulk}}(\omega)},
\end{equation}
where $\Gamma_{\mathrm{cav}}$ is calculated from the cavity Green tensor using a quasi-normal-mode expansion \cite{Sauvan2013,Lalanne2018}. The emitter is positioned at the center of the MoSe$_2$ monolayer and represented by an in-plane circularly polarized dipole, $\mathbf{d}=(\hat{\mathbf{x}}+i\hat{\mathbf{y}})/\sqrt{2}$, consistent with the valley-selective optical transitions of monolayer TMDCs \cite{Wang2018}. The reference emission rate $\Gamma_{\mathrm{bulk}}$ corresponds to the same dipole in homogeneous bulk MoSe$_2$ \cite{Binkowski2025}. For each cavity, we report the maximum Purcell factor obtained from its emission spectrum \cite{Carminati2022,Romeira2018}. Finally, the optical confinement factor describes the fraction of the electric-field energy residing in the active MoSe$_2$ monolayer \cite{Seidler2013}:
\begin{equation}
\label{eq:confinement}
\Gamma_{\mathrm{active}} = \frac{\int_{V_{\mathrm{MoSe_2}}} \mathbf{E}^*(\mathbf{r}) \cdot \mathrm{Re}[\boldsymbol{\varepsilon}(\mathbf{r})]\,\mathbf{E}(\mathbf{r})\,d^3r}{\int_{V} \mathbf{E}^*(\mathbf{r}) \cdot \mathrm{Re}[\boldsymbol{\varepsilon}(\mathbf{r})]\,\mathbf{E}(\mathbf{r})\,d^3r},
\end{equation}
where $V_{\mathrm{MoSe_2}}$ denotes the volume of the active monolayer and $V$ denotes the electromagnetic integration domain. All values reported in the next sections refer to the cavity mode with the largest contribution to $F(\omega)$.
 
\subsection{Mirror-strength mapping and deterministic design of the two-dimensional nanobeam taper}
\label{sec:2-2}

The taper design starts from the band structure of the periodic nanobeam. For each combination of lattice period $a$ and transverse hole semiaxis $r_y$, we calculate the two TE-like band edges at the Brillouin-zone boundary, $k=\pi/a$, using the unit-cell model described in Sec.~\ref{sec:2-4}. The lower and upper band-edge frequencies, $f_1$ and $f_2$, correspond to the dielectric and air bands, respectively. Following the mirror-strength approach \cite{QuanLoncar2011}, we define
\begin{equation}
\label{eq3}
\gamma(a,r_y)=\left\{ \left[\frac{f_2-f_1}{f_2+f_1}\right]^2 -
\left[\frac{f_0-f_{\mathrm{mid}}}{f_{\mathrm{mid}}}\right]^2\right\}^{1/2},
\qquad
f_{\mathrm{mid}}=\frac{f_1+f_2}{2},
\end{equation}
where $f_0=c/\lambda_0$ is the design frequency and $\lambda_0=780$ nm. The mirror strength characterizes the
attenuation of the field within the bandgap of the corresponding waveguide with a periodic arrangement of elliptical holes. It depends both on the width of the bandgap and on the position of the design frequency relative to its center. Geometries for which $f_0$ lies outside the bandgap are excluded in the simulations.

By evaluating Eq.~(\ref{eq3}) over $140\leq a\leq190$ nm and $33\leq r_y\leq120$ nm, we obtain a two-dimensional mirror-strength landscape. The central unit cell is chosen to be $(a,r_y)=(145.89,33.00)$ nm, where $\gamma_c=0.0117$, while the maximum mirror strength $\gamma_{\mathrm{max}}=0.098$ occurs at $(172.55,72.89)$ nm. These geometries define the inner and outer endpoints of the taper. The purpose of the taper is to connect the central region to the surrounding mirrors while maintaining mode continuity through a gradual variation of the local band structure. In a conventional one-parameter design, this transition is restricted to a prescribed variation of either $a$ or $r_y$. Here, both parameters are allowed to change. An important consequence is that a given mirror strength generally corresponds to several geometries: the contours of constant $\gamma$ form curves in the $(a,r_y)$ plane. We therefore prescribe the desired mirror-strength profile first and use the remaining geometric freedom to select a continuous trajectory through the map.

The nanobeam cavity contains 15 tapered holes on each side of its center, followed by 10 holes forming the outer mirror. The longitudinal hole semiaxis is fixed at $r_x=33.0$ nm, which serves as a practical lower bound compatible with nanofabrication limits while preserving sufficient tuning range for the transverse semiaxis ($r_y \ge r_x$). Fixing $r_x$ reduces the geometric optimization to the two parameters $a$ and $r_y$, with circular holes recovered at the lower bound $r_y = 33.0~\text{nm}$. Numbering the tapered holes from the center outward, we prescribe
\begin{equation}
\label{eq4}
\gamma_m= \gamma_c+ (\gamma_{\mathrm{max}}-\gamma_c) \left(\frac{m-1}{14}\right)^p, \qquad m=1,\ldots,15.
\end{equation}
The exponent $p$ determines how rapidly the mirror strength increases away from the cavity center. A linear profile is obtained for $p = 1$, which corresponds to the prescription of Ref.~\cite{QuanLoncar2011}, whereas $p < 1$ produces a steeper initial increase followed by a more gradual approach to the outer mirror. The profiles corresponding to $p=0.2$, 0.25, 0.3, 0.5, 0.7, 1.0, and 1.3 were compared through full-cavity simulations, as discussed in Sec.~\ref{sec:3-3}. The design reported here uses $p=0.25$.

Equation~(\ref{eq4}) specifies a sequence of target mirror strengths, but not a unique sequence of hole geometries. Each target $\gamma_m$ defines an iso-$\gamma$ contour in the two-dimensional map, and the corresponding pair $(a_m,r_{y,m})$ must be selected from that contour. The pair selection proceeds from the innermost hole toward the mirror, with each new unit cell chosen to maintain a gradual evolution of both the band structure and the associated Bloch-mode field. For each hole, candidate geometries are taken from the appropriate iso-$\gamma$ contour at distances between 0.5 and 15 nm from the preceding point in the $(a,r_y)$ plane. The design frequency must remain inside the local bandgap, allowing a numerical tolerance of 0.2 THz. In addition, its relative position within the gap,
\begin{equation}
t_m= \frac{f_0-f_{1,m}}{f_{2,m}-f_{1,m}},
\end{equation}
must satisfy $t_m\geq0.02(m-1)/14$. This condition prevents the selected trajectory from approaching the dielectric band edge too closely as it progresses toward the outer mirror.

Bandgap compatibility alone does not guarantee a smooth optical transition of the light field in the tapered region of the nanobeam. Two neighboring unit cells can have similar mirror strengths while supporting substantially different field distributions. To avoid such abrupt changes, we compare their Bloch-mode electric fields through the normalized overlap
\begin{equation}
\label{eq5}
\eta= \frac{\left| \sum_{\mathbf r} \mathbf E(\mathbf r)\cdot \mathbf E'^{*}(\mathbf r) \right|^2} 
{\left(\sum_{\mathbf r}|\mathbf E(\mathbf r)|^2\right) \left(\sum_{\mathbf r}|\mathbf E'(\mathbf r)|^2\right)},
\end{equation}
where the fields are evaluated on a common spatial grid \cite{Johnson2002}. For each candidate, the relevant mode is identified by its largest overlap with the mode selected for the preceding unit cell. Candidates with $\eta<0.4$ are rejected. We also require the bandgap-center frequency to change by no more than 6 THz between neighboring cells, with a relaxed limit of 10 THz for the final hole. These conditions favor transitions between compatible Bloch modes rather than geometries selected solely by their mirror strength.

The remaining trajectories are ranked first according to the monotonicity of the bandgap-center frequency and then by the cost function
\begin{equation}
\label{eq6}
J=\sum_{m=2}^{15} \left[ -\ln\eta_m+ \alpha(1-\cos\theta_m) \right],
\qquad \alpha=0.15.
\end{equation}
The first term penalizes changes in the Bloch-mode field between successive unit cells. The second penalizes changes in the direction of the trajectory in the two-dimensional parameter space, suppressing unnecessary bends even when the neighboring modes have substantial overlap. The turning angle $\theta_m$ between consecutive steps is evaluated using a metric that weights changes in $a$ and $r_y$ by the local sensitivities $|\partial f_{\mathrm{mid}}/\partial a|$ and $|\partial f_{\mathrm{mid}}/\partial r_y|$. The highest-ranked trajectory is retained. The outermost tapered hole is selected separately near the maximum of the mirror-strength map. Among the geometries that preserve the mode connection to hole 14, we retain the one with the largest mirror strength. The resulting trajectory is then mapped onto a 1 nm geometric grid by rounding $a$ and $r_y$ and selecting, within the corresponding integer neighborhood, the geometry closest to the prescribed mirror strength. Full-wave simulations are used to assess the effect of this discretization. Unless stated otherwise, the cavity results in Table~\ref{tab1} correspond to the ideal, undiscretized geometry. The geometric parameters of the optimized two-parameter design are reported to 0.01~nm in Table~\ref{tab:geometry} of Appendix~A.

For comparison, we also consider two conventional one-parameter tapers and an untapered cavity. In the $a$-only design, $r_y=73.33$ nm is fixed and the period follows $a_m=150.82+22.24[(m-1)/14]^2$ nm. In the $r_y$-only design, $a=173.33$ nm is fixed and $r_{y,m}=72.88+39.80[(15-m)/14]^2$ nm. Both references use quadratic profiles and terminate near the high-mirror-strength region of the map. The untapered reference uses $(a,r_y)=(145.89,33.00)$ nm throughout. All reference geometries are simulated without discretization.

\subsection{Nanobeam geometry, material properties and electromagnetic simulations}
\label{sec:2-4}

\begin{figure}[htbp]
\centering
\includegraphics[scale=0.951]{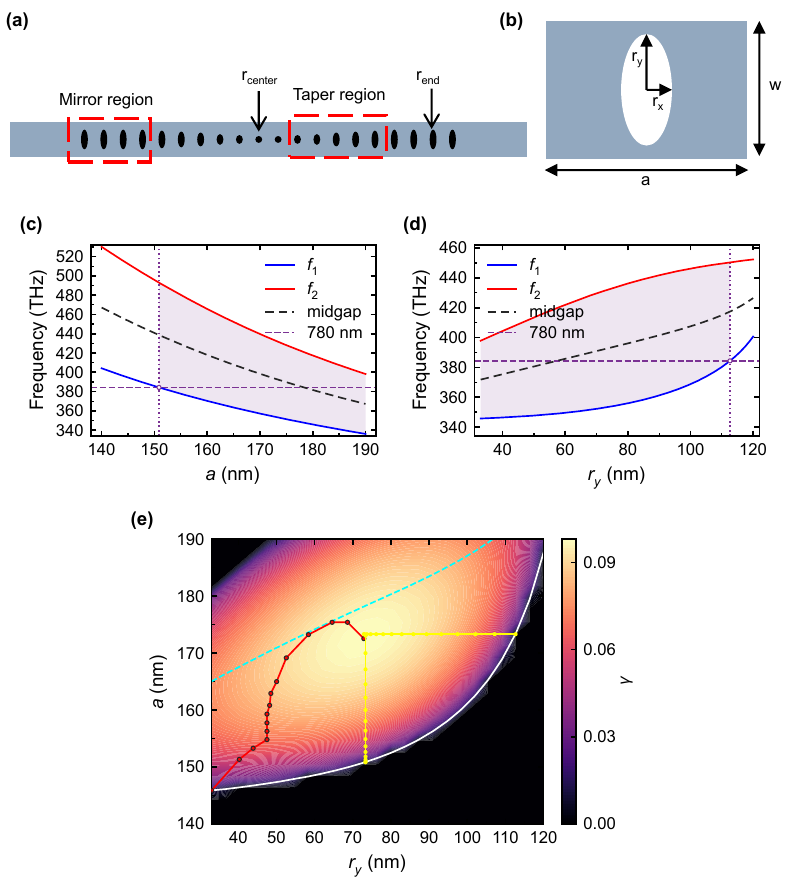}
\caption{Physical limitation of one-parameter tapering and the rationale for a two-dimensional design space. (a) Top view of the full nanobeam, indicating the taper region at the cavity center and the mirror regions at both ends. (b) Unit cell, defining the lattice constant $a$, the elliptical hole semi-axes $r_{x}$ and $r_{y}$, and the beam width $w$, with $r_{x}$ = 33.0 nm fixed throughout. (c) The dielectric band edge $f_1$, the air band edge $f_2$ and the midgap along the cut at fixed $r_y$ = 73.33 nm, as functions of the lattice constant. The horizontal dashed line indicates the design frequency corresponding to $\lambda_0=780$ nm. The dotted line marks a = 150.9 nm, where $f_1$ crosses it and 780 nm enters the gap. (d) Same quantities along the cut at fixed a = 173.33 nm. The shaded area is the range of $r_y$ over which 780 nm lies inside the gap. The window closes at $r_y$ = 112.6 nm (dotted line and circle), where $f_1$ crosses it, and the gap center crosses it at $r_y$ = 57.3 nm. (e) Two-dimensional $(a, r_y)$ bandgap and mirror-strength ($\gamma$) map. Red: the two-parameter trajectory for $p = 0.25$. Yellow: the $a$-only and $r_y$-only reference tapers of (c) and (d). Solid white line: center line, where $f_1$ equals the design frequency. Dashed cyan line: mirror line, where the midgap equals the design frequency. Here, varying $a$ predominantly shifts the bandgap center, whereas varying $r_y$ tunes the mirror strength $\gamma$.}
\label{fig1}
\end{figure}

The simulated structure is a photonic-crystal nanobeam of width $w=250$ nm, comprising 15 tapered holes and 10 mirror holes on each side of the cavity center, as illustrated in Fig.~\ref{fig1}(a). The multilayer stack consists, from bottom to top, of a 200 nm SiO$_2$ substrate region, 45 nm WS$_2$, 10 nm hBN, a 0.7 nm MoSe$_2$ monolayer, 10 nm hBN, and 45 nm WS$_2$, with a 50 nm air region above the structure. The elliptical holes extend through the van der Waals multilayer but not into the SiO$_2$ substrate. The unit-cell geometry is shown in Fig.~\ref{fig1}(b). The hole semiaxes $r_x$ and $r_y$ are defined along the longitudinal ($x$) and transverse ($y$) directions, respectively. Throughout this work, $r_x=33.0$ nm, while the lattice period $a$ and transverse semiaxis $r_y$ are varied systematically along the taper. The structure is symmetric about $x=0$. For the optimized design, the nanobeam extends half a period beyond the outermost hole, giving a half-length of $l=x_{25}+a_{15}/2=4.159~\mu$m.

The relative permittivities are evaluated at the design wavelength of 780 nm and treated as frequency independent. For WS$_2$, the anisotropic dielectric response is described by the in-plane components $\varepsilon_{xx}=\varepsilon_{yy}=17.360$ and the out-of-plane component $\varepsilon_{zz}=6.33$ \cite{Munkhbat_refractive2022}. The remaining materials are modeled using isotropic relative permittivities of $\varepsilon_{\mathrm{hBN}}=4.41$ \cite{Lee2019}, $\varepsilon_{\mathrm{MoSe_2}}=27.091$ \cite{Hsu2019}, $\varepsilon_{\mathrm{SiO_2}}=2.1346+0.0039i$ \cite{Rodriguez-deMarcos2016}, and $\varepsilon_{\mathrm{air}}=1$.

The band structures of the periodic nanobeam and the resonant modes of the finite cavities are calculated using the finite-element method (FEM) implemented in JCMsuite \cite{Pomplun2007,Burger2008}. The periodic unit-cell calculations employ Bloch boundary conditions at $k=\pi/a$ and a symmetry plane through the center of the beam. They provide the band-edge frequencies used to construct the mirror-strength map and the Bloch fields used in the mode-overlap calculations. For the latter, fields from neighboring unit cells are sampled on a common Cartesian grid. The cavity figures of merit are evaluated from full three-dimensional simulations in which the MoSe$_2$ monolayer is represented explicitly.

\section{Design and analysis of the two-parameter cavity}
\label{sec:3}

This section applies the two-parameter design framework to construct and evaluate the all-van der Waals nanobeam cavity. We first examine the physical interpretation of the photonic bandgap landscape and the taper trajectory construction, followed by an assessment of the resulting cavity figures of merit, spatial field confinement, and sensitivity to fabrication perturbations.

\subsection{Physical interpretation of the two-parameter bandgap landscape}
\label{sec:3-1}

The advantage of varying both the lattice period $a$ and the transverse hole semiaxis $r_y$ becomes apparent from their different effects on the photonic bandgap. Figures~\ref{fig1}(c) and \ref{fig1}(d) show the dielectric and air band edges, $f_1$ and $f_2$, together with the midgap frequency, along two cuts through the parameter space. In the first, $r_y=73.33$ nm is fixed while $a$ varies and in the second, $a=173.33$ nm is fixed while $r_y$ varies. These cuts also correspond to the geometrical constraints imposed on the two single-parameter reference tapers.

Increasing $a$ from 140 to 190 nm shifts the midgap frequency downward from 467.2 to 367.2 THz, while reducing the bandgap width from 125.9 to 62.2 THz [Fig.~\ref{fig1}(c)]. Thus, the lattice period strongly controls the spectral position of the bandgap, although changes in $a$ also affect its width. The response to $r_y$ is different. Increasing $r_y$ from 33 to 120 nm at fixed $a=173.33$ nm raises the midgap frequency from 371.8 to 426.5 THz, while the bandgap width varies nonmonotonically, reaching 80.8 THz near $r_y=85.9$ nm [Fig.~\ref{fig1}(d)]. Over these parameter ranges, the average shift of the midgap frequency per nanometer is approximately 3.2 times larger for $a$ than for $r_y$. The two parameters therefore provide different, although not independent, means of controlling the bandgap.

For cavity design, however, a wide bandgap is not sufficient: the target frequency $f_0=c/(780~\mathrm{nm})\approx384.35$ THz must also lie within it. Along the $a$-dependent cut, the target frequency enters the bandgap at $a=150.9$ nm, when the dielectric band edge crosses $f_0$. Consequently, the widest bandgap along this cut does not necessarily provide the strongest reflection at the target frequency. Similarly, along the $r_y$-dependent cut, $f_0$ remains inside the bandgap only up to $r_y=112.6$ nm. Within this interval, the mirror strength increases from 0.0615 to a maximum of 0.0979 near $r_y=73.6$ nm before decreasing toward zero at the band edge.

This behavior follows directly from the definition of mirror strength. Introducing the bandgap width $G=f_2-f_1$ and the normalized position of the target frequency within the gap, $t=(f_0-f_1)/G$, Eq.~(\ref{eq3}) can be written as
\begin{equation}
\gamma= \frac{G}{f_{\mathrm{mid}}}\sqrt{t(1-t)}.
\end{equation}
For a fixed bandgap width and midgap frequency, $\gamma$ is largest when the target frequency lies at the center of the gap ($t=0.5$), and it vanishes at either band edge. In the actual two-parameter landscape, both $G$ and $t$ vary with geometry. The strongest mirror is therefore determined by their combined variation, rather than by maximizing the bandgap width alone.

Figure~\ref{fig1}(e) brings these effects together in the $(a,r_y)$ plane. The map includes geometries for which $f_1(a,r_y)<f_0<f_2(a,r_y)$ and reaches its maximum mirror strength, $\gamma_{\mathrm{max}}=0.098$, at $(a,r_y)=(172.55,72.89)$ nm. At this point, the bandgap width is 79.3 THz and the target frequency lies at $t=0.382$, slightly below the midgap frequency. The map therefore shows why restricting the taper to either parameter alone is unnecessarily limiting: different combinations of $a$ and $r_y$ can provide the same mirror strength while producing different local band structures. The level sets of the mirror strength are therefore curves in the $(a,r_y)$ plane rather than isolated points, and a prescribed profile selects a sequence of such curves. This design freedom is exploited in the trajectory construction examined next.

\subsection{Construction and validation of the taper trajectory}
\label{sec:3-2}

\begin{figure}[!t]
\centering
\includegraphics[scale=0.99]{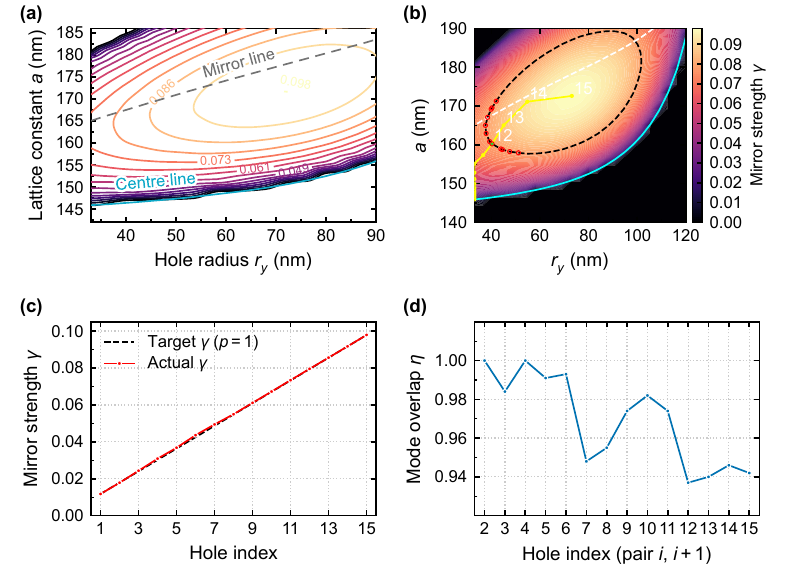}
\caption{Deterministic construction of the two-parameter taper trajectory, illustrated for a linear mirror-strength profile ($p=1$). (a) Mirror-strength map of the periodic beam in the ($a$, $r_y$) plane: the contours are the level sets of Eq.~(\ref{eq3}), the thick curve is the target skeleton of Eq.~(\ref{eq4}) for p = 1, the dashed line is the Mirror line, along which the design frequency sits at the center of the gap, and the solid line is the Center line, where the design frequency enters the gap at the dielectric band edge and $\gamma$ vanishes. (b) Beam-search construction: dashed black contour of the target $\gamma$, candidate points generated at step 12 (red circles), the selected point (green star), and the final $p = 1.0$ trajectory (yellow line). (c) Target versus achieved $\gamma$ as a function of hole index along the taper. (d) Squared normalized overlap $\eta$, Eq.~(\ref{eq5}), between the field of the candidate section and that of the adjacent section fixed in the previous iteration step.}
\label{fig2}
\end{figure}

The two-dimensional mirror-strength landscape provides a family of geometries with the same attenuation parameter $\gamma$, rather than a unique geometry for each target value. This freedom allows the taper to follow a prescribed mirror-strength profile while adjusting the local band structure to maintain continuity between neighboring sections. Figure~\ref{fig2} illustrates how this principle is used to construct a deterministic trajectory in the $(a,r_y)$ plane. For clarity, the construction is shown for the linear profile ($p=1$), while the final cavity design uses $p=0.25$, as discussed in Sec.~\ref{sec:3-3}.

Figure~\ref{fig2}(a) shows the mirror-strength contours together with the sequence of target values $\gamma_m$ prescribed by Eq.~(\ref{eq4}). The trajectory starts from the weakly reflecting central geometry, $(a,r_y)=(145.89,33.00)$ nm, where $\gamma_c=0.0117$, and approaches the strongest available mirror geometry near $(172.55,72.89)$ nm, where $\gamma_{\mathrm{max}}=0.098$. The map also identifies two useful reference curves: the band-edge boundary, where the target frequency coincides with the dielectric band edge and $\gamma$ vanishes, and the Mirror line, where the target frequency lies at the center of the local bandgap. The maximum mirror strength does not necessarily occur on the midgap line, because the bandgap width also varies with geometry. Consequently, the desired increase in $\gamma$ cannot be associated with a unique change in either $a$ or $r_y$.

For each hole, the prescribed value $\gamma_m$ defines a contour from which admissible geometries are selected. Figure~\ref{fig2}(b) illustrates this selection for one step of the trajectory. The candidate geometries satisfy the bandgap and geometric-continuity constraints described in Sec.~\ref{sec:2-2}, while their Bloch-mode fields are compared with those of the preceding section. The normalized overlap $\eta$ favors transitions between locally similar modes, and the trajectory cost also penalizes abrupt changes in direction. These criteria are intended to reduce the modal mismatch introduced by the taper, which can otherwise couple the confined mode to unwanted guided or radiative channels. Each section represents a perturbation of its neighbor. When consecutive sections support similar fields, the transition approaches the adiabatic limit and scattering is expected to remain weak. Conversely, stronger modal mismatch can introduce additional losses and distort the longitudinal mode profile. The overlap therefore enters the construction as a criterion for maintaining optical mode continuity rather than geometrical continuity alone.

Interestingly, the resulting trajectory is not a straight line in the parameter space. For the linear profile illustrated in Fig.~\ref{fig2}, primarily the lattice period increases over approximately the first ten holes, while $r_y$ remains close to its lower bound. Toward the outer end of the taper, the increase in mirror strength is achieved mainly by increasing $r_y$, with smaller changes in $a$. This change in direction reflects the different sensitivities of the bandgap to the two parameters. Rather than imposing a fixed relation between $a$ and $r_y$, the construction uses whichever combinations satisfy the target mirror strength and the local mode-matching constraints.

The accuracy of the construction is evaluated in Fig.~\ref{fig2}(c), which compares the target mirror strength with the values obtained from the selected geometries. For the illustrated trajectory with $p=1$, the maximum absolute deviation is $7\times10^{-4}$, corresponding to 0.7\% of $\gamma_{\mathrm{max}}$. For the selected $p=0.25$ design, the maximum deviation is $4\times10^{-4}$, or 0.4\% of $\gamma_{\mathrm{max}}$. Thus, the discrete sequence of unit cells closely reproduces the prescribed mirror-strength profile.

Figure~\ref{fig2}(d) provides a complementary assessment of the local mode continuity. For the $p=1$ trajectory, the squared normalized overlap between adjacent tapered sections ranges from 0.937 to 1.000, with a mean of 0.969. The smallest overlap occurs toward the outer part of the taper, where the trajectory changes more strongly in the $r_y$ direction. The consistently high overlap indicates that the selected geometries produce gradual changes in the local Bloch-mode field, although this criterion alone does not determine the radiative loss of the complete cavity.

Together, these results establish that the two-dimensional construction closely follows a prescribed mirror-strength profile while maintaining local mode continuity along the taper. The second geometric parameter provides additional freedom to control these two aspects, which are intrinsically linked in a single-parameter taper. Along a coordinate line of the map, both the mirror strength and the evolution of the local mode are governed by the variation of the same geometric parameter. Along a contour, however, the mirror strength remains fixed, while the remaining geometric freedom can be exploited to improve mode continuity. The essential difference therefore lies not in the taper function itself, but in the relationship between the two quantities controlled by the taper. The implications of this additional design freedom for the quality factor and mode volume are quantified in Sec.~\ref{sec:3-3}.
\begin{figure}[!bp]
\centering
\includegraphics[scale=0.99]{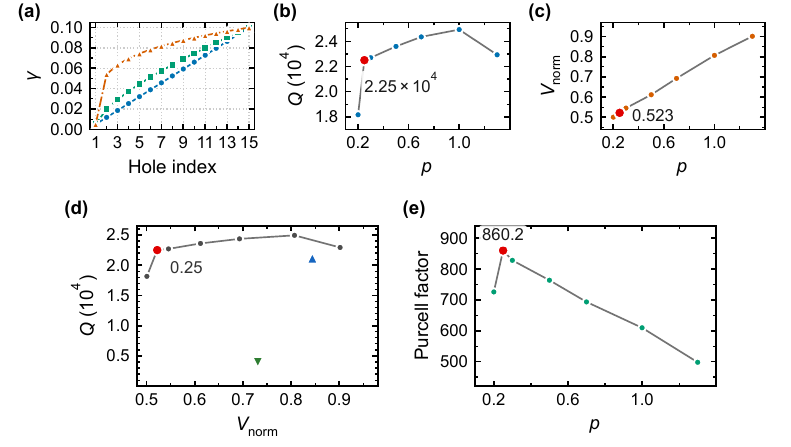}
\caption{Control of the $Q$-$V$ trade-off through the nonlinear mirror-strength gradient. The target mirror-strength profile follows Eq.~(\ref{eq4}), with the exponent p setting how quickly the mirror strength rises toward the mirrors. (a) Target $\gamma$ skeletons for selected exponents p: $p = 1.0$ (blue circles, dashed line), $p = 0.7$ (green squares, dash-dotted line), and $p = 0.25$ (orange triangles, dash-dot-dotted line). (b) $Q$ versus $p$, where the design with optimal Purcell factor ($p=0.25$) is highlighted in red. (c) Normalized mode volume $V_{\mathrm{norm}}$ versus p, with the same marker. (d) $Q$ versus $V_{\mathrm{norm}}$, with $p$ encoded along the two-parameter trajectory (gray curve), the optimal design at $p = 0.25$ marked (red circle), and the $a$-only (blue upward triangle) and $r_y$-only (green downward triangle) designs shown as single-parameter references. (e) Purcell factor versus $p$, with the same marker. A larger $p$ produces a shallower potential well and a larger mode volume, while a smaller $p$ steepens the mirror-strength rise and lowers the quality factor. The optimum at $p=0.25$ reaches $Q=2.25 \times 10^4$, $V_{\mathrm{norm}}=0.523$ and a Purcell factor of 860. Both single-parameter references lie below it, at $2.12 \times 10^4$ and $V_{\mathrm{norm}}=0.844$ for the $a$-only design, and 3941.6 and 0.731 for the $r_y$-only design.}
\label{fig3}
\end{figure}

\subsection{Influence of the mirror-strength profile on cavity performance}
\label{sec:3-3}

The mirror-strength profile determines how optical confinement develops from the cavity center toward the periodic mirrors. Its shape is controlled by the exponent $p$ in Eq.~(\ref{eq4}), while the central and outer mirror strengths remain fixed. As shown in Fig.~\ref{fig3}(a), decreasing $p$ produces a steeper increase in mirror strength near the cavity center and a more gradual approach to the outer mirrors. The exponent therefore provides a means of adjusting the longitudinal confinement of the cavity mode without changing the prescribed endpoints of the taper.

Figures~\ref{fig3}(b) and \ref{fig3}(c) show the resulting quality factor and normalized mode volume. The highest quality factor in the investigated range, $Q = 2.49 \times 10^4$, occurs for the linear profile ($p=1$). Reducing $p$ to 0.25 decreases $Q$ to $2.25 \times 10^4$, whereas a further reduction to $p = 0.2$ causes a pronounced drop to $1.82 \times 10^4$. The mode volume exhibits the opposite trend, decreasing from $V_{\mathrm{norm}}=0.902$ at $p=1.3$ to 0.501 at $p=0.2$. At such small exponents, most of the mirror-strength variation is concentrated within the first few unit cells near the cavity center, resulting in a much more abrupt spatial transition across the discrete taper sections. Thus, increasing the longitudinal confinement through a steeper mirror-strength profile comes at the expense of the cavity quality factor, particularly for the smallest investigated exponents. If $Q$ alone were the criterion, the linear profile would therefore be the better design, but the choice of $p$ is made through the Purcell factor, which weighs $Q$ against $V$.

The competition between these quantities is illustrated in the $Q$-$V_{\mathrm{norm}}$ plane in Fig.~\ref{fig3}(d). The corresponding peak Purcell factors, calculated for the in-plane circularly polarized dipole in the MoSe$_2$ monolayer, are shown in Fig.~\ref{fig3}(e). The Purcell factor reaches its maximum among the investigated profiles at $p=0.25$, where $Q=2.25 \times 10^4$, $V_{\mathrm{norm}}=0.523$, and the peak Purcell factor is 860. Although $p=0.2$ produces a smaller mode volume, its lower quality factor results in less Purcell enhancement. We therefore select $p=0.25$ for the subsequent analysis.

The benefit of the two-parameter taper is assessed by a comparison with the single-parameter reference designs in Fig.~\ref{fig3}(d) and Table~\ref{tab1}. The $a$-only taper yields $Q=2.12 \times 10^4$ and $V_{\mathrm{norm}}=0.844$, whereas the $r_y$-only taper yields $Q=3.94 \times 10^3$ and $V_{\mathrm{norm}}=0.731$. The selected two-parameter design achieves a higher quality factor and a substantially smaller mode volume than either reference. Its peak Purcell factor is 1.75-fold higher than that of the $a$-only taper and 7.95-fold that of the $r_y$-only taper.

\begin{table}[!t]
\centering
\caption{Quality factor $Q$, normalized mode volume $V_{\mathrm{norm}}$, Purcell factor, resonance wavelength $\lambda$, and confinement factor $\Gamma_{\mathrm{active}}$ of the MoSe$_2$ monolayer for the no-taper, $r_y$-only, $a$-only and optimized two-parameter ($p = 0.25$) designs. The optimized two-parameter cavity combines the highest quality factor with the smallest mode volume, resulting in the largest Purcell enhancement and thereby outperforming both single-parameter designs.}
\label{tab1}
\begin{tabular}{lccccc}
\toprule
Design & $Q$ & $V_{\mathrm{norm}}$ & Purcell factor & $\lambda$ (nm) & $\Gamma_{\mathrm{active}}$ \\
\midrule
No taper & $1.30 \times 10^3$ & 2.497 & 11 & 785.3 & 1.22\% \\
$r_y$-only taper & $3.94 \times 10^3$ & 0.731 & 108 & 812.5 & 1.09\% \\
$a$-only taper & $2.12 \times 10^4$ & 0.844 & 492 & 791.4 & 1.20\% \\
Optimized 2D & $2.25 \times 10^4$ & 0.523 & 860 & 807.6 & 1.22\% \\
\bottomrule
\end{tabular}
\end{table}

The resonance wavelengths of the four designs range from 785.3 to 812.5 nm, despite their common design wavelength of 780 nm. Because the mirror-strength map is derived from ideal periodic unit cells, the actual resonance of the finite cavity depends on the complete taper geometry. In principle, this spectral offset can be compensated by uniformly rescaling the in-plane dimensions ($a$, $r_x$, and $r_y$) to match the target wavelength. By contrast, the active-layer confinement factor remains within 1.09\%--1.22\%, indicating that the longitudinal taper has a comparatively small influence on the fraction of electric-field energy contained in the MoSe$_2$ monolayer.

The superior two-parameter design thus provides a more favorable combination of quality factor, mode volume, and Purcell enhancement than the investigated single-parameter references. The longitudinal field distributions underlying these differences are examined next.

\begin{figure}[!b]
\centering
\includegraphics[scale=0.992]{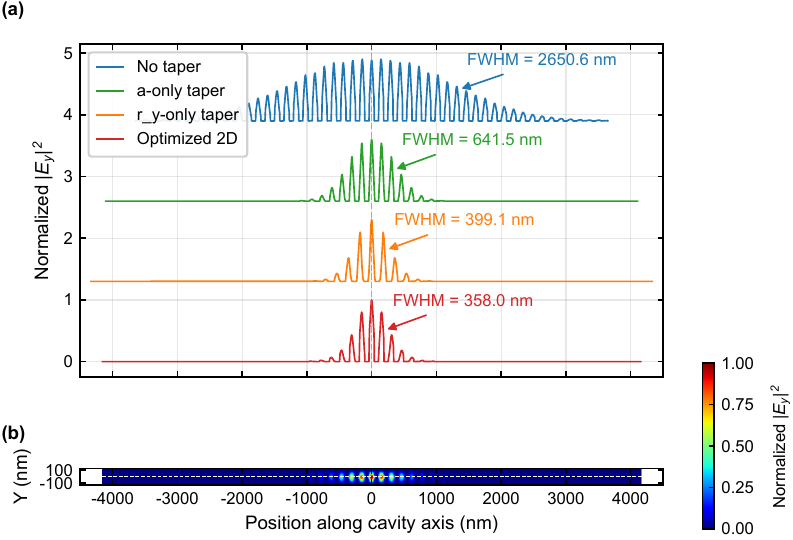}
\caption{Longitudinal mode shaping produced by the additional design freedom. (a) Normalized longitudinal $|E_y|^2$ profiles along the cavity axis for the no-taper, $a$-only, $r_y$-only and optimized two-parameter designs. Each profile is normalized to its own maximum and offset vertically for clarity. The envelope FWHM decreases from 2650.6 nm (no taper) to 641.5 nm ($a$-only), 399.1 nm ($r_y$-only) and 358.0 nm (optimized 2D). (b) Intensity distribution of the optimized two-parameter design in the x–y plane. The white dashed line, parallel to the cavity axis, marks the cut from which the profiles in (a) are extracted. The narrowing of the longitudinal envelope accompanies the simultaneous improvement in Q and mode volume (Table~\ref{tab1}).}
\label{fig4}
\end{figure}
\subsection{Longitudinal field confinement and mode volume}
\label{sec:3-4}

To understand how the two-parameter taper reduces the cavity mode volume, we compare the longitudinal field distributions of the untapered cavity, the two single-parameter reference designs, and the selected two-parameter cavity ($p=0.25$). Figure~\ref{fig4}(a) shows the normalized $|E_y|^2$ profiles along the nanobeam axis, with each profile normalized to its own maximum.

The untapered cavity exhibits the broadest longitudinal field distribution, with an envelope full width at half maximum (FWHM) of 2650.6 nm. Introducing an $a$-only taper reduces this width to 641.5 nm, while the $r_y$-only taper confines the field more strongly, giving a FWHM of 399.1 nm. The two-parameter design produces the narrowest envelope, with a FWHM of 358.0 nm. The additional geometrical freedom therefore allows the field to be concentrated more strongly around the cavity center than in either single-parameter reference.

This narrowing is consistent with the reduction in normalized mode volume reported in Table~\ref{tab1}. Because the beam width and vertical layer structure are unchanged between the designs, their different longitudinal field distributions make an important contribution to the observed differences in mode volume. However, the longitudinal FWHM is not itself a measure of mode volume, which depends on the full three-dimensional electric-energy distribution and its maximum.

The $r_y$-only taper illustrates why strong spatial localization alone is insufficient to obtain a high-performance cavity. Although its longitudinal envelope is only slightly broader than that of the two-parameter design, its quality factor is substantially lower ($3.94 \times 10^3$ compared with $2.25 \times 10^4$). Notably, what distinguishes the two designs is not only the longitudinal field envelope but also how it is achieved. A single-parameter taper follows a single coordinate line of the map, where the mirror strength and the local mode profile are both governed by the variation of the same geometric parameter. Increasing confinement therefore also modifies the local band structure, without an additional degree of freedom to compensate for the resulting modal mismatch. The two-parameter trajectory, in contrast, allows the prescribed mirror strength to be achieved through different combinations of both geometric parameters, enabling the selection of strongly reflecting sections while maintaining Bloch-mode continuity between neighboring sections. The two-parameter taper thus combines strong longitudinal confinement with a comparatively high quality factor, rather than improving one quantity at the expense of the other.

Figure~\ref{fig4}(b) shows the in-plane intensity distribution of the selected two-parameter cavity. The field is concentrated near the center of the nanobeam, and the indicated longitudinal cut corresponds to the profiles compared in Fig.~\ref{fig4}(a). Together, these results provide a spatial interpretation of the reduced mode volume achieved by the two-parameter design.

\subsection{Vertical field confinement and active-layer coupling in a realistic heterostructure}
\label{sec:3-5}

\begin{figure}[htbp]
\centering
\includegraphics[scale=0.992]{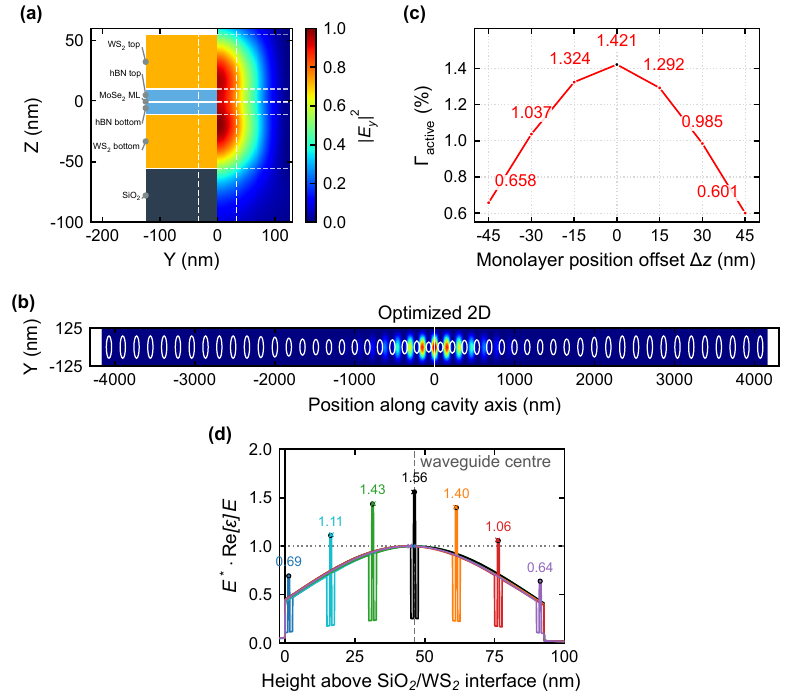}
\caption{Vertical field confinement and active-layer positioning in the multilayer nanobeam cavity.
(a) Cross-sectional geometry and simulated cavity-field distribution for the nominal two-parameter design, with the MoSe$_2$ monolayer encapsulated between two 10 nm hBN spacers. (b) In-plane field-intensity distribution at the MoSe$_2$ monolayer position in the nominal cavity. (c) Active-layer confinement factor $\Gamma_{\mathrm{active}}$ as a function of the vertical monolayer displacement $\Delta z$. For this displacement study, the hBN spacer thickness is 1 nm on each side of the monolayer, and the surrounding WS$_2$ thicknesses are adjusted while maintaining a constant total WS$_2$ thickness of 90 nm. (d) Vertical profiles of the electric-energy-density quantity $\mathbf{E}^{*}\cdot \mathrm{Re}[\boldsymbol{\varepsilon}]\,\mathbf{E}$ at the cavity center for selected monolayer displacements in the 1 nm-spacer configuration.}
\label{fig5}
\end{figure}

The longitudinal taper determines the spatial confinement of the cavity mode along the nanobeam. Its interaction with the embedded MoSe$_2$ monolayer also depends on the vertical field distribution. Figure~\ref{fig5}(a) shows the cross section of the optimized cavity, with the MoSe$_2$ monolayer encapsulated between two 10 nm hBN spacers and embedded between WS$_2$ layers. The corresponding field distribution illustrates the vertical confinement of the cavity mode within the multilayer nanobeam. Figure~\ref{fig5}(b) shows the in-plane field intensity at the monolayer position, demonstrating that the active layer intersects the spatially localized cavity mode. For this nominal configuration, the calculated active-layer confinement factor is $\Gamma_{\mathrm{active}}=1.215\%$.

To investigate the sensitivity of the active-layer confinement to its vertical positioning in the heterostructure, we consider a separate geometry in which the MoSe$_2$ monolayer is encapsulated between two very thin (1 nm) hBN layers, thereby minimally influencing the effective refractive index of the heterostructure cavity. Its position is displaced by $\Delta z$ relative to the center of the nanobeam, while the thicknesses of the surrounding WS$_2$ layers are adjusted to $45+\Delta z$ and $45-\Delta z$ nm. The total WS$_2$ thickness therefore remains constant at 90 nm. This configuration differs from the nominal 10 nm-spacer design and is used specifically to examine the dependence of field confinement on the vertical position of the monolayer.

Figure~\ref{fig5}(c) shows the resulting active-layer confinement factor $\Gamma_{\mathrm{active}}$ as a function of $\Delta z$. The maximum value of 1.421\% is obtained for the centered monolayer ($\Delta z=0$). Displacing the monolayer toward either surface reduces its overlap with the cavity field. For positive displacements of 15, 30, and 45 nm, the confinement factor decreases to 1.292\%, 0.985\%, and 0.601\%, respectively. The corresponding values for negative displacements are 1.324\%, 1.037\%, and 0.658\%. The slight asymmetry between the two displacement directions is consistent with the different dielectric environments above and below the nanobeam, namely air and the SiO$_2$ substrate.

The vertical electric-energy-density profiles in Fig.~\ref{fig5}(d) provide a physical interpretation of this behavior. The quantity $\mathbf{E}^* \cdot \mathrm{Re}[\boldsymbol{\varepsilon}]\,\mathbf{E}$ is concentrated near the central region of the multilayer structure, so moving the monolayer away from this region reduces the fraction of electric-field energy contained within it. The relatively high permittivity of MoSe$_2$ also produces a localized enhancement of the electric-energy density at the monolayer position. This enhancement should not be interpreted as an equivalent enhancement of the electric-field amplitude, because the energy density depends on both the field and the local permittivity.

Across the investigated displacement range, the cavity resonance wavelength varies by approximately 3.4 nm. Thus, the vertical displacement changes the calculated active-layer confinement factor substantially without producing a comparably large spectral shift. For the investigated geometry, central placement of the MoSe$_2$ monolayer provides the largest electric-energy confinement of the cavity mode within the active layer. This supports the use of a centrally embedded monolayer in the proposed heterostructure.

\subsection{Sensitivity to fabrication imperfections}
\label{sec:3-6}

We finally assess the sensitivity of the selected two-parameter cavity ($p=0.25$) to deviations from its nominal geometry arising from fabrication-induced imperfections. Three numerical tests are considered: a change in the geometrical discretization, systematic dimensional offsets, and random geometrical perturbations. Together, these tests assess the robustness of the cavity performance against representative deviations from the nominal design.

\begin{figure}[!t]
\centering
\includegraphics[scale=0.993]{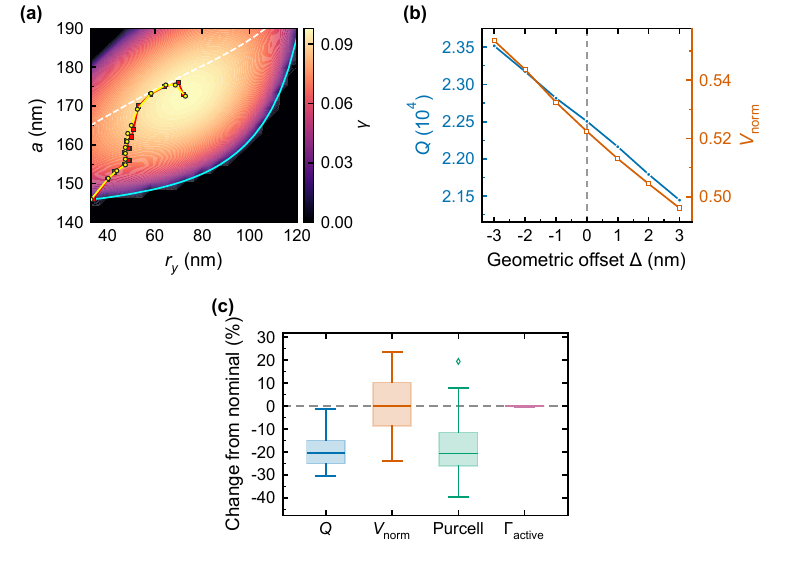}
\caption{
Sensitivity of the optimized two-parameter cavity to geometrical discretization and fabrication-related perturbations. (a) Ideal trajectory (yellow) and its discretized representation on a 1 nm grid (red). The solid cyan and dashed white lines denote the center and mirror lines shown in Fig.~\ref{fig1}(e), respectively. (b) Quality factor $Q$ and normalized mode volume $V_{\mathrm{norm}}$ as functions of a common dimensional offset $\Delta$ applied to the lattice period $a$ and hole dimensions $r_x$ and $r_y$ throughout the structure, with $-3\leq\Delta\leq+3$ nm. (c) Distribution of the calculated cavity properties for 20 realizations with independently sampled perturbations of $a$, $r_x$, and $r_y$ within $\pm 5$ nm. The results are expressed as percentage deviations from the nominal-design values, indicated by the horizontal dashed line at zero.}
\label{fig6}
\end{figure}

We first evaluate the effect of representing the cavity geometry with a 1 nm discretization, as illustrated in Fig.~\ref{fig6}(a). Relative to the nominal calculation, the quality factor changes from $2.25 \times 10^4$ to $2.24 \times 10^4$, while the normalized mode volume increases from 0.523 to 0.526. The peak Purcell factor decreases from 860 to 850, and the resonance wavelength shifts from 807.6 to 807.3 nm [Table~\ref{tab2}]. These changes, all small relative to the nominal values, indicate limited sensitivity to the investigated geometrical discretization. This test concerns the numerical representation of the structure rather than a physical fabrication perturbation.

\begin{table}[htbp]
\centering
\caption{Cavity properties of the ideal two-parameter design and of its
representation on a 1 nm grid.}
\label{tab2}
\begin{tabular}{lccc}
\toprule
Quantity & Ideal & 1 nm grid & Relative $\Delta$ (\%) \\
\midrule
$Q$                        & $2.25 \times 10^4$ & $2.24 \times 10^4$ & $-$0.44 \\
$V_\mathrm{norm}$          & 0.523    & 0.526    & $+$0.57 \\
Purcell factor             & 860     & 850     & $-$1.16 \\
$\lambda$ (nm)                 & 807.6    & 807.3    & $-0.04$ \\
\bottomrule
\end{tabular}
\end{table}

To investigate systematic dimensional errors, we apply a common offset $\Delta$ to the lattice period $a$ and the hole dimensions $r_x$ and $r_y$ throughout the cavity. For $\Delta$ ranging from $-3$ to $+3$ nm, the quality factor varies between $2.14 \times 10^4$ and $2.35 \times 10^4$, while the normalized mode volume ranges from 0.496 to 0.553 [Fig.~\ref{fig6}(b)]. The peak Purcell factor remains between 843.1 and 868.2, corresponding to a variation of less than 3\% relative to the nominal value. In contrast, the resonance wavelength shifts from 802.4 to 812.3 nm. Thus, the peak Purcell enhancement is comparatively insensitive to these correlated dimensional offsets, whereas the resonance wavelength is more strongly affected.

We next examine random geometrical errors. In each of 20 realizations, the 25 holes in one half of the cavity ($x > 0$) are perturbed independently, while mirror symmetry is preserved across the cavity center plane ($x = 0$). Specifically, each hole's local lattice period $a$, longitudinal semiaxis $r_x$ and transverse semiaxis $r_y$ are shifted by offsets drawn from a uniform distribution between $-5$ and $+5$ nm. Fig.~\ref{fig6}(c) summarizes the results. Values below are given as the mean and one standard deviation over the 20 realizations. The quality factor has a mean of $1.83 \times 10^4$ with a standard deviation of $1.83 \times 10^3$, compared with $2.25 \times 10^4$ for the nominal design. The normalized mode volume is $0.527\pm0.068$, and the peak Purcell factor decreases to $706\pm125$. Relative to the nominal cavity, the mean quality factor and Purcell factor are reduced by approximately 19\% and 18\%, respectively. The active-layer confinement factor remains between 1.210\% and 1.217\%, while the largest observed resonance-wavelength shift is 9.4 nm.

The different responses of these quantities help distinguish the effects of geometrical perturbations. The relatively small changes in $\Gamma_{\mathrm{active}}$ indicate that the fraction of electric-field energy contained in the MoSe$_2$ monolayer is largely preserved. The more pronounced changes in $Q$ and peak Purcell factor show, however, that the resonant cavity response remains sensitive to local geometrical disorder. Furthermore, a shift in resonance wavelength can reduce the enhancement experienced by an emitter operating at a fixed transition frequency, even when the peak Purcell factor remains high.

Overall, the selected two-parameter cavity maintains substantial optical enhancement under the investigated perturbations. The systematic offsets produce relatively small changes in peak Purcell enhancement, whereas random errors lead to a measurable reduction in average performance. These results provide an initial assessment of fabrication sensitivity rather than a comprehensive prediction of device yield.

\section{Discussion}
\label{sec:4}

The main advantage of the proposed approach is that it uses the local band structure of the periodic nanobeam to guide the construction of a cavity with multiple varying geometric parameters. Rather than prescribing separate taper functions for the lattice period and hole dimensions, the desired longitudinal mirror-strength profile defines a sequence of contours in the two-dimensional parameter map. The remaining geometric freedom can then be used to select a continuous trajectory which favors high modal overlap between neighboring Bloch modes, thereby promoting near-adiabatic transitions between unit cells. This provides a systematic connection between the local properties of the periodic waveguide and the geometry of the finite cavity.

An important practical benefit is the separation of taper construction from full-cavity electromagnetic simulation. The band-structure map and Bloch modes are calculated from periodic unit cells, and the taper trajectory is determined from these data using prescribed selection criteria. Full three-dimensional simulations are then required to assess the resulting cavity performance and to select the mirror-strength exponent. The method therefore does not eliminate numerical optimization entirely, but reduces the design problem to a structured search in a physically interpretable parameter space. Compared with approaches that repeatedly evaluate full cavities during optimization \cite{LalauKeraly2013,Christiansen2021,Molesky2018}, this distinction offers a potential computational advantage, although a quantitative comparison of computational cost has not been performed.

The present results also identify several limitations. The mirror-strength map is obtained from an ideal periodic waveguide and does not fully describe the radiation losses or resonant frequency of the finite cavity. Consequently, a prescribed mirror-strength profile does not by itself guarantee a particular quality factor, mode volume, or resonance wavelength. These quantities must still be verified using three-dimensional simulations. Furthermore, the material permittivities are treated as frequency independent, and the model does not include additional scattering from fabrication-induced surface roughness \cite{Borselli2005,Vlasov2004}. The sensitivity studies show that random geometric deviations can noticeably reduce the cavity performance, while resonance shifts may affect coupling to an emitter at a fixed transition wavelength.

The underlying construction is not inherently restricted to the particular nanobeam geometry or material stack investigated here but provides a general design and optimization strategy for nanobeam cavities. Provided that a suitable bandgap region and compatible Bloch modes can be identified, analogous parameter maps could be constructed for other material systems and operating wavelengths. Additional geometric degrees of freedom, such as the longitudinal hole semiaxis $r_x$, could also be incorporated by extending the map to higher dimensions. Such extensions would increase the cost of mapping the parameter space and the complexity of trajectory selection, but would offer further freedom to balance optical confinement, radiation loss, and fabrication constraints. Establishing the performance and computational efficiency of these extensions remains a subject for future investigation.

\section{Conclusion}
\label{sec:5}

We have presented a deterministic, band-structure-guided method for designing nanobeam photonic crystal cavities with two independently varying geometric parameters. By mapping the mirror strength as a function of the lattice period $a$ and transverse hole semiaxis $r_y$, a prescribed longitudinal mirror-strength profile is translated into a continuous taper trajectory. The geometry is constructed using local bandgap properties, Bloch-mode overlap, and geometrical continuity, reducing reliance on repeated full-cavity optimization.

Applied exemplarily to a multilayer WS$_2$/hBN/MoSe$_2$ heterostructure, the selected two-parameter cavity achieves a quality factor of $Q=2.25\times10^4$, an effective mode volume of 0.523$(\lambda/n_\mathrm{eff})^3$, and a peak Purcell factor of 860 for an in-plane circularly polarized dipole in the MoSe$_2$ monolayer. The Purcell factor exceeds those of the investigated $a$-only and $r_y$-only reference designs by factors of 1.75 and 7.95, respectively. The additional geometric freedom thus enables stronger spatial confinement while maintaining a high cavity quality factor.

The sensitivity analysis further shows that the peak Purcell enhancement is comparatively stable under the investigated systematic dimensional offsets, although random geometrical perturbations, mimicking technological imperfections, reduce its mean value by approximately 18\%. Together, these results demonstrate the potential of two-dimensional bandgap landscapes as a systematic design framework for compact photonic crystal cavities with strong light-matter interaction, particularly for all-vdW nanolasers.

\appendix
\section*{Appendix A. Geometric parameters of the optimized nanobeam cavity}
\label{app:geometry}

The geometry of the optimized two-parameter nanobeam cavity ($p = 0.25$) is specified by the 15 pairs of lattice period and transverse hole semiaxis ($a_m$, $r_{y,m}$) listed in
Table~\ref{tab:geometry}, with a fixed longitudinal hole semiaxis of $r_x = 33.0$~nm. The construction of the taper is described in Sec.~\ref{sec:2-2}. Hole $m = 1$ is the innermost hole and is circular ($r_{y,1} = 33.0$~nm). Holes $m = 16,\ldots,25$ repeat the geometry of hole 15, forming the outer mirror region. The geometry is mirrored about the cavity center, resulting in a total of 50 holes.

The geometric parameters are reported to a precision of 0.01~nm and correspond to the ideal, undiscretized two-parameter design investigated in the main text. The corresponding geometry discretized to a 1~nm grid is shown in Fig.~\ref{fig6}(a).

\begin{table}[htbp]
\centering
\caption{Lattice period $a_m$ and transverse hole semiaxis $r_{y,m}$ of the optimized two-parameter taper ($p = 0.25$). The longitudinal hole semiaxis is fixed at $r_x = 33.0$~nm, and holes $m = 16,\ldots,25$ repeat the geometry of hole 15.}
\label{tab:geometry}
\begin{tabular}{ccc}
\toprule
$m$ & $a_m$ (nm) & $r_{y,m}$ (nm) \\
\midrule
1  & 145.89 & 33.00 \\
2  & 151.34 & 40.25 \\
3  & 153.30 & 43.88 \\
4  & 154.82 & 47.50 \\
5  & 156.28 & 47.50 \\
6  & 157.76 & 47.50 \\
7  & 159.30 & 47.50 \\
8  & 160.83 & 48.20 \\
9  & 162.92 & 48.52 \\
10 & 165.00 & 50.03 \\
11 & 169.17 & 52.57 \\
12 & 173.25 & 58.38 \\
13 & 175.42 & 64.59 \\
14 & 175.42 & 68.61 \\
15 & 172.55 & 72.89 \\
\bottomrule
\end{tabular}
\end{table}

\begin{backmatter}
\bmsection{Funding}
We acknowledge funding by the Senate of Berlin, within Berlin Quantum and the Program for the Promotion of Research, Innovation and Technology (ProFIT) cofinanced by the European Regional Development Fund (ERDF, Application No. 0206824, SQALE) and by the German Research Foundation via grant RE2974/42-1 (project ID: 576694304). Y. Z. acknowledges support from the China Scholarship Council.

\bmsection{Acknowledgements} The authors thank Dr. Sven Burger and Dr. Felix Binkowski from the Zuse Institute Berlin (ZIB) for their valuable advice and technical support with the numerical electromagnetic simulations.

\bmsection{Disclosures}
The authors declare no conflicts of interest.

\bmsection{Data availability}
Data underlying the results presented in this paper can be obtained from the corresponding authors upon reasonable request.

\end{backmatter}

\FloatBarrier 
\bibliography{refs}

\end{document}